# Systematic bias in relation to the choice of time-scale in recurrent event analysis

Yin Bun Cheung,[1,2,3] * Xiangmei Ma,[1] Eric Finkelstein [2,4]

1. Centre for Biomedical Data Science, Duke-NUS Medical School, National University of Singapore, 8 College Road, Singapore 169857
2. Programme in Health Services Research and Population Health, Duke-NUS Medical School, National University of Singapore, 8 College Road, Singapore 169857
3. Tampere Center for Child, Adolescent and Maternal Health Research, Tampere University, Arvo Ylpön katu 34, Tampere 33520, Finland
4. Lien Centre for Palliative Care, Duke-NUS Medical School, National University of Singapore, 8 College Road, Singapore 169857

* Corresponding author:

Professor Yin Bun Cheung, Duke-NUS Medical School, 8 College Road, Singapore 169857

Email: yinbun.cheung@duke-nus.edu.sg

# ABSTRACT

Prentice, Williams and Peterson proposed a Cox-type regression model for analysis of recurrent event times with stratification for event history using either time-on-study or gap time for the time-scale. However, this model suffers a selection bias arising from frailty (unobserved heterogeneity). The conditional frailty model was developed to address this. We refer to the conditional frailty model using time-on-study or gap time as CF-TOS and CF-GT, respectively. There is no consensus regarding the circumstances under which each time-scale is appropriate. We show that when baseline hazard (intensity) function is increasing or decreasing over time, the estimation of exposure effect using gap time leads to bias towards or away from the null, respectively. A “flexible” conditional frailty model using gap time (Flexi-CF-GT) and accounting for the start-time of each spell of follow-up may potentially prevent this bias. Simulation confirms that CF-GT is systematically biased when baseline hazard is not constant over time. With time-varying hazards, CF-TOS tends to give substantially smaller bias and lower root mean square error than CF-GT. Flexi-CF-GT have intermediate performance between them. When baseline hazard is constant, CF-GT tends to have smaller root mean square error. We analyze emergency department visit rate among cancer patients and find expected direction of differences between the models’ findings. We emphasize that the choice of time-scale should consider the pattern of baseline hazard in the application context. We also caution against simulation studies that only consider constant baseline hazard.

# 1. INTRODUCTION

In a seminal paper, Prentice, Williams and Peterson (PWP) proposed a Cox-type regression model for analysis of recurrent events with stratification for event history [1]. The stratification aims to remove the influence of the relationship between event history and event intensity as a nuisance, a phenomenon known as event dependence [2]. PWP suggested the use of either time-on-study (TOS) or gap time (GT) as candidates for the time-scale. Figure 1 illustrates the concepts of the two time-scales by showing three hypothetical subjects who have at least one event before censoring. On the TOS time-scale, the subjects’ at-risk time for their second (or third) event starts at when their own first (or second) event has been observed. In contrast, on the GT time-scale, the starting time of follow-up is reset to zero after each event. We refer to these two versions of the model as PWP-TOS and PWP-GT, respectively.

[Figure 1 about here]

Kelly and Lim noted that that PWP-TOS is a counting process formulation and a stratified version of the Andersen-Gill model [3]. PWP did not discuss the relative merits of the two time-scales and the potential of bias arising from the choice. Therneau and Grambsch described both time-scales but did not compare their performance against each other [4]. Following PWP, we use the terms hazard and intensity function interchangeably here. Based on simulations using a time-constant baseline hazard function, Kelly and Lim concluded that PWP-GT is a useful model [3]. However, opinions on the choice of time-scale have remained divided. For example, Hougaard criticized the shortcomings of GT concept such as the first gap time having a different interpretation because there does not need to be an event observed at time zero [5].

PWP implicitly assumed the absence of frailty, which is also known as unobserved heterogeneity or omitted covariates [4,6,7]. In the presence of frailty, both PWP-TOS and PWP-GT suffer a selection bias. This is because a subject in an exposed (treatment) group does not have the same probability of progressing to the next event stratum as compared to a subject with the same level of frailty in an unexposed group, unless the exposure has no effect. This selection process generates a bias towards the null value. Since frailty is always present to some degree, it is recommended to use analytic models that recognize its presence [8-10]. Box-Steffensmeier and De Boef proposed the conditional frailty (CF) model, which is a PWP-GT model with addition of a frailty term on the multiplicative scale [2]. Xu and Cheung proposed an EM algorithm for the implementation of the CF model [11]. The implementation allows the choice of TOS or GT time-scale. We refer to them as CF-TOS and CF-GT, respectively.

Several simulation studies evaluated the PWP and CF models using data generating processes based on time-constant baseline hazard functions [2-4]. We consider the systematic bias arising from the choice of time-scale when baseline hazard is not constant. Figure 2 gives an illustration of the underlying log-hazard functions of three subjects with different levels of exposure, with ln(HR) = 0.69 and 1.10 for the red and green functions as compared to the reference (blue), respectively, by scenarios with increasing, decreasing and time-constant hazards (rows 1 to 3, respectively). The solid and dashed segments of the lines represent the time to first event and time to second event, respectively. The times of the first events were generated according to the expectation of the distributions defined by the three log-hazard functions. Column (a) shows $ln[h_{0j}(t)]$ in relation to TOS, $j$ = 1 or 2. Note that for time to first event, TOS equals GT. Column (b) shows that the ln(HR) of 0.69 and 1.10 between the functions in red and green as compared to the reference (blue) after the first event is maintained by the use of TOS regardless of the slope of the functions. In contrast, column (c) shows that the use of GT leads to bias. With increasing log-hazard functions, the ln(HR) narrowed to 0.18 and 0.33 for the red and green lines as compared to the reference (blue), representing a 40% and 54% under-estimation of the HR, respectively. By “under-estimation” we mean “bias towards the null”, or vice versa. On the other hand, with decreasing log-hazard functions, the HR’s were over-estimated (biased away from the null) by 63% and 82%, respectively. In both cases, the magnitude of bias is related to the level of HR. It is only when the baseline log-hazard function is constant over time that the GT time-scale would not generate a bias. Online Supplementary Figures S1 and S2 show that the bias associated with the use of GT similarly arises when there is event dependence that is persistent or transient over time.

[Figure 2 about here]

In Section 2 we will define the statistical models. In Section 3, we will conduct and report simulation studies that evaluate the models and time-scales with different patterns of baseline hazards. Section 4 reports a case study of the rate of emergency department visit among cancer patients. Section 5 provides some concluding remarks.

## 2. STATISTICAL MODELS

Let $h_{ij}(t)$ be the event hazard for the *i*-th subject ($i = 1, 2, 3, \ldots, n$) at risk for the *j*-th event ($j = 1, 2, 3, \ldots, n_i$) at time $t$. The conditional frailty models using time-on-study (CF-TOS) or gap time (CF-GT) specify the hazard function as:

$$h_{ij}\left(t \,|Y_{ij}(t), \omega_i, \boldsymbol{X}_{ij}^T(t)\right) = Y_{ij}(t)\omega_i h_{0j}(t) \exp\left(\boldsymbol{X}_{ij}^T(t)\boldsymbol{\beta}\right), \qquad (1)$$

where $t$ represents time-on-study or gap time as illustrated in Figure 1, $Y_{ij}(t)$ is the at-risk indicator, $h_{0j}(\cdot)$ is the unspecified baseline hazard function specific to the *j*-th event, $\boldsymbol{X}_{ij}(t) = \left(x_{ij1}(t), \ldots, x_{ijp}(t)\right)^T$ is a $p \times 1$ vector of possibly time-varying covariates, $\boldsymbol{\beta} = \left(\beta_1, \ldots, \beta_p\right)^T$ is the associated regression coefficient vector, and $\omega_i$ is a subject-specific frailty assumed to follow a Gamma distribution with mean 1 and variance $\sigma^2$ [2,11]. They differ from the PWP-TOS and PWP-GT only in the presence or absence of $\omega_i$.

From Figure 2, it can be seen that the bias associated with GT is caused by confounding by the start time of the spell of follow-up. To utilize GT while controlling the confounding, one may consider augmenting the stratum-specific baseline hazard function in the CF-GT model from $h_{0j}(t)$ to:

$$e^{\alpha t_{ij-1}} h_{0j}(t)$$

where $t_{ij-1}$ is the start time (in terms of TOS) of the at-risk duration in the *j*-th stratum ($j \geq 2$) and $\alpha$ is the common coefficient to be estimated from data. This is a special case of the “flexible models” described by Hougaard [5] and is equivalent to inclusion of $t_{ij-1}$ as a covariate that varies between strata but remains constant over time within stratum. We refer to this conditional frailty model using gap time as Flexi-CF-GT. While such a model structure has been described in the literature, it has not been empirically evaluated. Our motivation for considering the flexible model is to control the bias induced by GT when hazard is not constant, as opposed to the pursue of flexibility *per se*. Given this purpose, we do not consider a TOS version of the flexible model.

The model parameters, $(\boldsymbol{\beta}, \sigma^2)$ for CF-TOS and CF-GT and $(\boldsymbol{\beta}, \sigma^2, \alpha)$ for Flexi-CF-GT, are estimated using the expectation-maximization algorithm with their standard errors estimated using Louis’s formula [7,11]. A practical issue is that the number of events and at-risk persons can be small in high-level strata, i.e. strata with large index *j* in equation (1). This generates instability in the estimation. As such, it is usually recommended that high-level strata be pooled to form one stratum [11-13]. In simulation we pool the high-level strata such that the pooled stratum includes at least 10 persons in each exposure group and the number of highest-level strata pooled is smallest to achieve the former requirement.

## 3. SIMULATION STUDY

### 3.1 Simulation methods and settings

We evaluate the three recurrent event analysis models by simulation. Recurrent event times $\{t_{ij}: i = 1,2, \ldots, n; j = 1,2, \ldots, n_i\}$ are generated from the Weibull model using the counting process timescale:

$$\lambda_i(t) = kt^{k-1}\omega_i \exp(\beta_0 + \beta_1 Z_i + E_i(t)), \qquad (2)$$

where $E_i(t) = \zeta \ln(N_i(t) + 1)$ is the effect of event dependence, with $N_i(t)$ being the number of events the $i$-th participant had experienced before time $t$, $Z_i$ is a binary exposure variable, and $\omega_i$ is as defined earlier. The simulation includes nine patterns defined by shape of baseline hazard and event dependence. Three patterns of baseline hazard representing increasing, decreasing and constant hazard are generated, using $k$ = 1.3, 0.7 and 1.0, respectively. Three patterns of event dependence representing no dependence, and hazard decreasing or increasing in relation to number of previous events are generated, using $\zeta$ = 0, −0.5 and 0.5, respectively. The reference set of scenarios is simulated with $\beta_1$ = ln(2), $\sigma^2 = 0.5$ and sample size (N) = 1000. Additional simulation varies $k$ to 1.5 or 0.5, $\beta_1$ to ln(3), $\sigma^2$ to 1, N to 500, and event dependence effect (from long-lasting as described above) to transient, defined by $E_i(t) = \sum_{j=1}^{N_i(t)} \psi e^{-0.5(t-t_{ij})} I(t_{ij} < t)$, with $\psi$ = −0.5 or 0.5. In the literature, $\zeta$ or $\psi$ larger than zero is referred to as “positive” event dependence, or vice versa [11].

For scenarios with no event dependence or long-lasting event dependence we use the method of inverse cumulative distribution function to generate the data. For scenarios with transient dependence we use the thinning algorithm [14]. The *strmcure* program in Stata is used for the estimation [11]. Relative bias (%) and root mean square error (RMSE) of the HR estimates are calculated from 500 replicates to evaluate systematic bias and overall accuracy. Coverage probability (CP) of 95% confidence intervals is also calculated. Details of simulation procedures are available in Online Supplementary Appendix 1.

### 3.2 Simulation results

Table 1 shows the results of the reference set of scenarios. When baseline hazard was constant over time, CF-GT had relative bias closed to zero percent regardless of patterns of event dependence, whereas CF-TOS had relative bias up to about 7%. However, when the hazard was decreasing or increasing over time, CF-GT suffered the expected over- and under-estimation, respectively. In contrast, the performance of CF-TOS was not affected by the patterns of baseline hazard. The magnitude of relative bias in CF-GT was substantial, up to about 24%. That was observed when baseline hazard was decreasing over time $(k = 0.7)$ and event dependence was positive $(\zeta = 0.5)$. Interestingly, the relative bias in CF-GT was less serious when baseline hazard was increasing over time $(k = 1.3)$ and event dependence was positive $(\zeta = 0.5)$, at about −11%. It appears that the under-estimation arising from using gap times in increasing hazard and the over-estimation arising from positive dependence observed in the other models partially cancelled out each other. When baseline hazard was not constant, Flexi-CF-GT tended to show larger relative bias than CF-TOS but less than CF-GT.

With decreasing baseline hazard, the higher level of bias with CF-GT also translated into larger RMSE than the other two models (Table 1). With increasing baseline hazard, CF-GT also had RMSE values larger than those of CF-TOS, except for the scenario with increasing hazard $(k = 1.3)$ and positive event dependence $(\zeta = 0.5)$. The RMSE of Flexi-CF-GT was roughly similar to CF-TOS but it varied between patterns of event dependence.

Online Supplementary Tables S1 to S3 show relative bias and RMSE in scenarios with larger frailty variance, smaller sample size, and transient effect dependence. The pattern of relative performance between the three models was similar to that shown in Table 1. Online Supplementary Tables S4 and S5 show that the disadvantages of CF-GT in relative bias and RMSE were more pronounced when the slope of baseline hazard was steeper or HR was larger. Online Supplementary Table S6 shows the coverage probability (CP) of the models. With constant baseline hazard and absence of event dependence, the CP of CF-GT was close to the nominal 95% level and it outperformed CF-TOS and Flexi-CF-GT. However, with decreasing or increasing baseline hazard, CF-GT had substantial under-coverage, as low as only 2% to 3% when baseline hazard was decreasing. CF-TOS and Flexi-CF-GT were not sensitive to changes in baseline hazards.

# 4. CASE STUDY

The Cost of Medical Care of Patients with Advanced Serious Illness in Singapore (COMPASS) is a prospective cohort study of 600 adult patients (age ≥21) with stage IV solid cancer, recruited between 2016 and 2018 from National Cancer Centre Singapore (NCCS) and National University Hospital System. Details of the study protocol and key findings about acute healthcare utilization have been published [15,16]. The baseline survey included a 7-item symptom burden scale (0-28 points), which is the independent variable in this study of ED visit rate. The participants provided consent for access to their electronic health records (EHR) held by their healthcare providers, which covered ED visits in the duration till 31 December 2021. The maximum observation time per person was about 5 years. The study is approved by SingHealth Centralized Institutional Review Board (2015-2781) and National University of Singapore Institutional Review Board (S-20-155).

Among the 598 participants who had complete survey data, there were 1147 ED visits during the study duration. The median and mean (SD) number of ED visits per person were 1 and 1.9 (2.4), respectively.

Figure 3 shows smoothed hazard functions by event history. Within each stratum there was a decline of hazard over time, with a proportional reduction of about 3/4 over 1500 days. With this pattern of declining hazard, we expect the use of gap time would induce an over-estimation of HR. However, part of the apparent decline may be the result of selection by frailty. The true level of decline may be less.

[Figure 3 about here]

Table 2 shows the results of analysis of ED visits in relation to symptom scores (per SD) using CF-TOS, CF-GT and Flexi-CF-GT. According to CF-TOS, there was only a weak association between ED hazard and symptom scores; coefficient = 0.080 (95% CI -0.007 to 0.167; $P=0.070$). Since the magnitude of bias arising from the use of gap time is dependent on the magnitude of association, the bias is expected to be small here. Still, CF-GT showed the expected, stronger association between the exposure and outcome, with coefficient = 0.10 (95% CI 0.001 to 0.199; $P=0.048$), whereas Flexi-CF-GT gave an estimate similar to that of CF-TOS. Furthermore, $\hat{\alpha}$ was negative, corresponding to about 45% reduction in hazard over 1500 days. Comparing to the roughly 3/4 reduction over the same period in Figure 3, it indicates that part of the apparent decline was due to frailty.

## 5. DISCUSSION

TOS is also known as “time since study starts” and “running time” [5]. Kelly and Lim noted that it is sometimes incorrectly referred to as “total time”, which has a different meaning in recurrent event analysis [3]. Total time is used in the Wei-Lin-Weissfeld model, which has been researched by previous studies and largely not recommended on logical and empirical grounds [3,4,17]. Total time should not be confused with TOS.

In addition to TOS, time since biological zero is also a counting process time-scale for recurrent event analysis. In population-based studies, age has been a recommended choice for the time-scale [18,19]. It is a special case of time since biological zero, when date of birth is time zero. In clinical context, date of disease onset is likely a meaningful biological time zero for many studies. Unfortunately, this is usually unknown or only roughly measured by patient recalls. Unless the baseline hazard is constant over time, the use of TOS instead of time since disease onset as time-scale generates unexplained differences in the level of baseline hazards. However, the difference between TOS start-time and the unknown biological time zero can be seen as part of the frailty and therefore does not generate an additional challenge to the conditional frailty model.

While the performance of using gap time and time-on-study in the analysis of recurrent events has been empirically evaluated, previous simulation studies were based on constant baseline hazard functions [2-4]. The key point of the present study is that the use of gap time in the conditional frailty model induces a systematic bias when the baseline hazard is not constant over time. This has been shown both graphically and empirically via simulation. The case study of ED visits in cancer patients also demonstrated the expected pattern of bias. On the other hand, if baseline hazard is constant, CF-GT tended to give smaller relative bias and RMSE than CF-TOS.

We explored the use of the “flexible model” with gap time formulation in the conditional frailty model. Its performance tended to be weaker than CF-TOS when baseline hazard was not constant and weaker than CF-GT when baseline hazard was constant over time. Therefore, it appears to have not much to recommend.

Due to sparse data in high-level strata, it has been recommended to pool those strata for analysis [12,13,15]. However, the pooling implies insufficient control for event dependence in the pooled stratum. Presence of residual event dependence explains the observations in simulation that the models tended to have larger bias and RMSE when there was event dependence. For CF-GT, the influences of positive event dependence and increasing hazards act in opposite direction and may partially cancelled out each other in this situation.

In conclusion, this work has highlighted the importance of not only consideration of baseline hazard pattern in the choice of time-scale in analysis of recurrent events but also the use of multiple baseline hazard patterns in simulation studies.

## Disclosure statement

The authors declare no potential conflicts of interest with respect to the research, authorship, and/or publication of this article.

## Funding

The methodological work was supported by the National Medical Research Council, Singapore (MOH-001487). The COMPASS study was funded by Singapore Millennium Foundation (2015-SMF-0003) and Lien Centre for Palliative Care (LCPC-IN14-0003).

## Disclaimer

Any opinions, findings and conclusions or recommendations expressed in this material are those of the authors and do not reflect the views of Ministry of Health / National Medical Research Council, Singapore, Singapore Millennium Foundation, or Lien Centre for Palliative Care.

## ORCID

Yin Bun Cheung https://orcid.org/0000-0003-0517-7625

Xiangmei Ma https://orcid.org/0000-0001-6526-1226

## Data availability statement

Stata codes for the simulation are available from https://github.com/Emily-MXM/TimeScale-ED. COMPASS study data are not publicly available due to restrictions on distribution of electronic health record data. Data are however available from the Lien Centre for Palliative Care upon reasonable request and approval of institutional review boards of SingHealth and National University Health Systems and the requesting institution.

**Table 1**. Relative bias (%) and root mean square error (RMSE) of the estimate of hazard ratio from CF-TOS, CF-GT and Flexi-CF-GT models, by pattens of baseline hazard ($k$) and levels of event dependency ($\zeta$); reference setting (details in Section 3.1).

| | | Relative bias (%) | | | RMSE | | |
| --- | --- | --- | --- | --- | --- | --- | --- |
| $k$ | $\zeta$ | CF-TOS | CF-GT | Flexi-CF-GT | CF-TOS | CF-GT | Flexi-CF-GT |
| 1.0 | 0 | -3.70 | -0.07 | -2.36 | 0.223 | 0.153 | 0.214 |
| 1.0 | -0.5 | -4.05 | -0.61 | -4.27 | 0.218 | 0.159 | 0.221 |
| 1.0 | 0.5 | 6.95 | 1.81 | 11.34 | 0.264 | 0.156 | 0.321 |
| 0.7 | 0 | -3.82 | 16.90 | 4.16 | 0.232 | 0.400 | 0.246 |
| 0.7 | -0.5 | -3.12 | 15.16 | 2.31 | 0.231 | 0.382 | 0.260 |
| 0.7 | 0.5 | 6.35 | 23.56 | 17.14 | 0.272 | 0.527 | 0.428 |
| 1.3 | 0 | -4.01 | -12.24 | -5.36 | 0.209 | 0.268 | 0.209 |
| 1.3 | -0.5 | -3.56 | -11.23 | -5.46 | 0.215 | 0.253 | 0.238 |
| 1.3 | 0.5 | 7.15 | -11.01 | 10.21 | 0.255 | 0.246 | 0.291 |

**Table 2**. Analysis of emergency department visits in relation to symptom scores in cancer patients.

| Model | Coef.[*] | Estimate | SE | P | 95% CI |
| --- | --- | --- | --- | --- | --- |
| CF-TOS | $\beta$ | 0.080 | 0.044 | 0.070 | (-0.007, 0.167) |
| CF-GT | $\beta$ | 0.100 | 0.051 | 0.048 | (0.001, 0.199) |
| Flexi-CF-GT | $\beta$ | 0.073 | 0.040 | 0.064 | (-0.004, 0.151) |
| | $\alpha$ | -0.012 | 0.004 | 0.001 | (-0.019, -0.005) |

[*] Per SD of the symptom score for $\beta$ and per 30 days for $\alpha$.

**Figure 1**. A hypothetical example of recurrent event times ($t$) and censoring times ($c$) of subject A ($t$=4; $c$=14), B ($t$=5,11; $c$=20) and C ($t$=12; $c$=20).

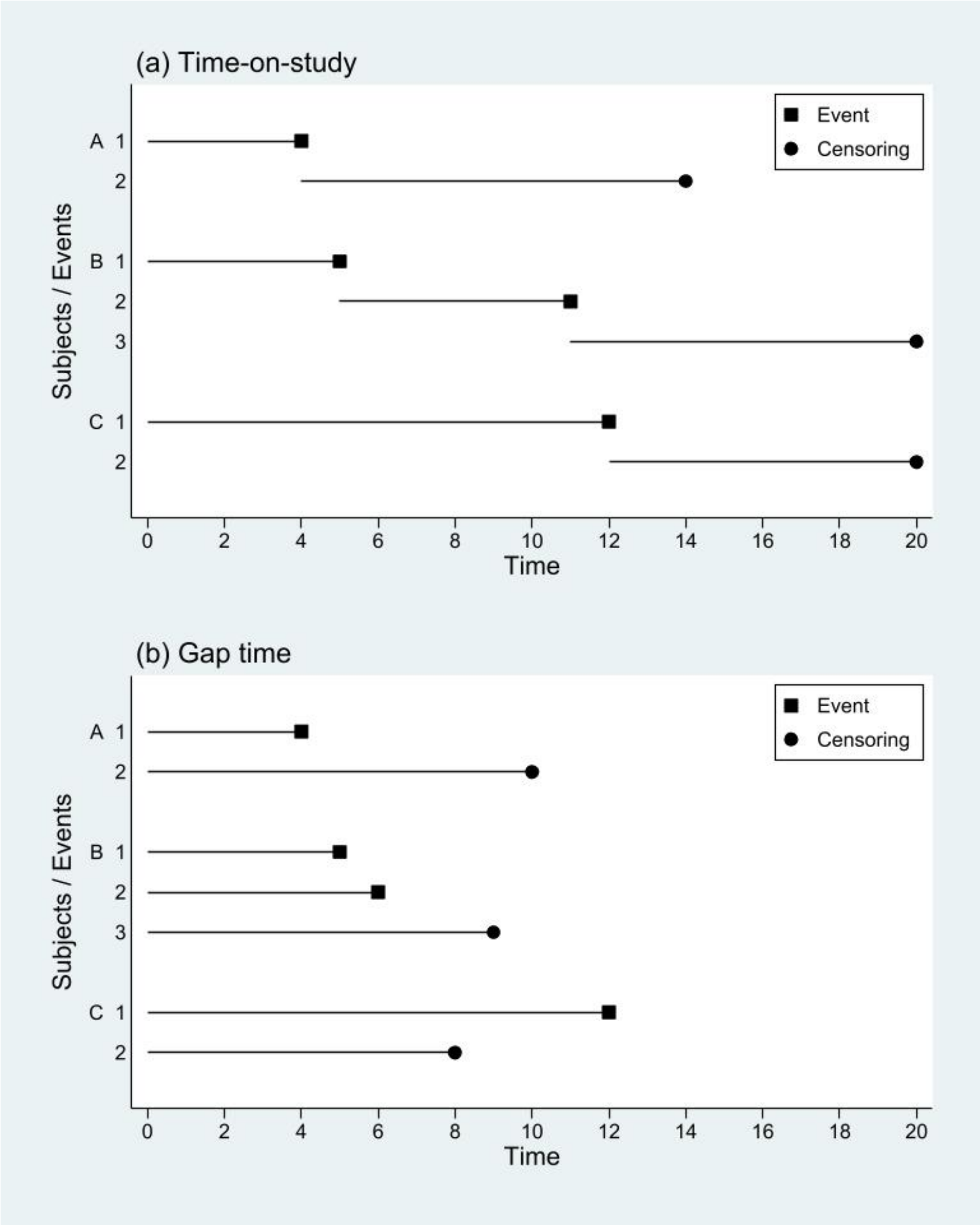

**Figure 2**. Hypothetical examples of the use of time-on-study (TOS) and gap time (GT) time-scales when hazard functions are increasing, decreasing or constant over time, in the absence of event dependence. In column (a), the red and green lines represent $\ln[h(t)]$ functions that are higher than the reference blue line by $\ln(2) = 0.69$ and $\ln(3) = 1.10$, respectively. Times of the first events are generated according to the expectation based on the three $\ln[h(t)]$ functions. Solid lines: hazards for time to first event; broken lines: hazards for time to second event after occurrence of the first event; solid dots: first events.

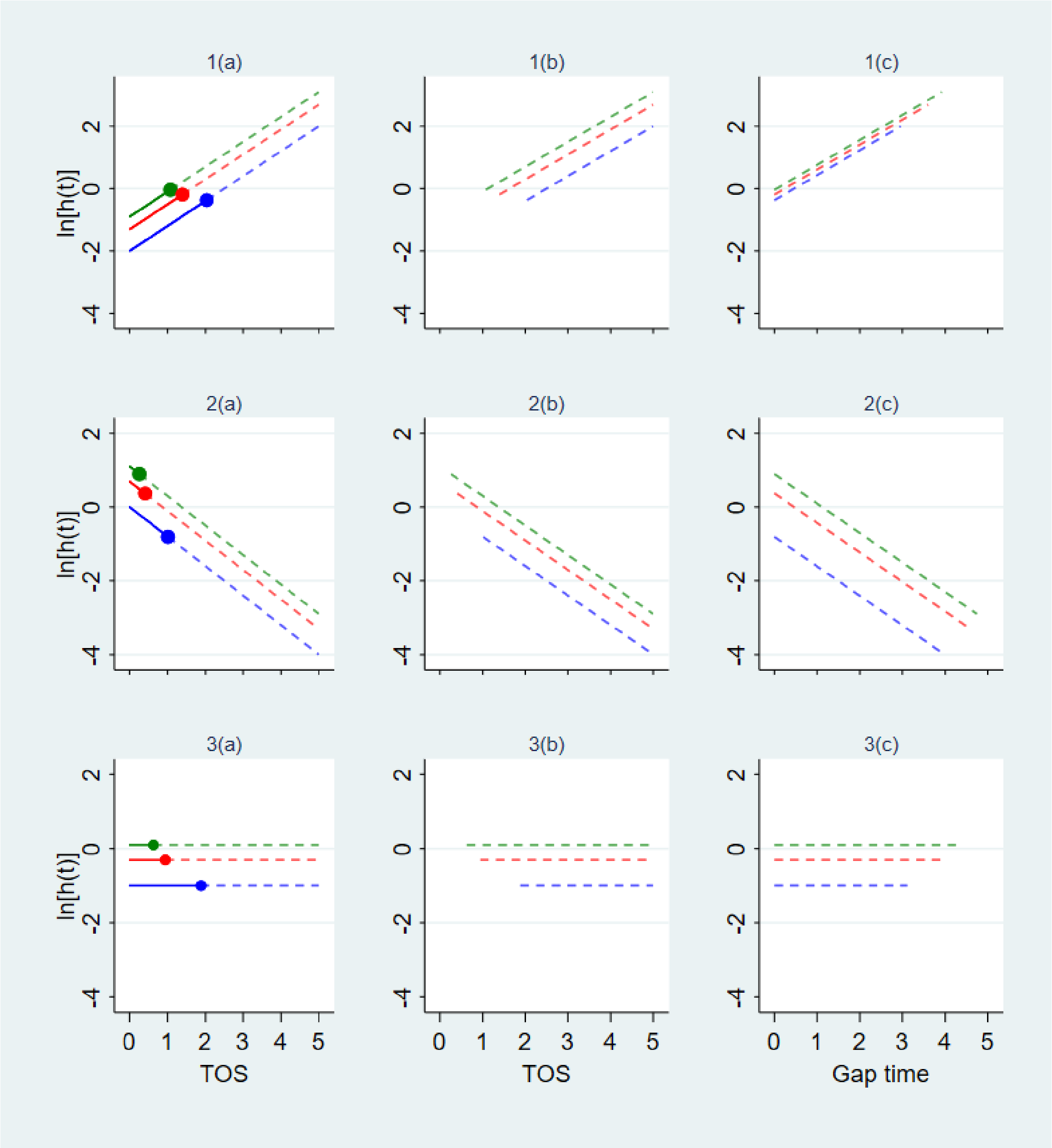

**Figure 3**. Smoothed hazard of emergency department visits by event history in cancer patients.

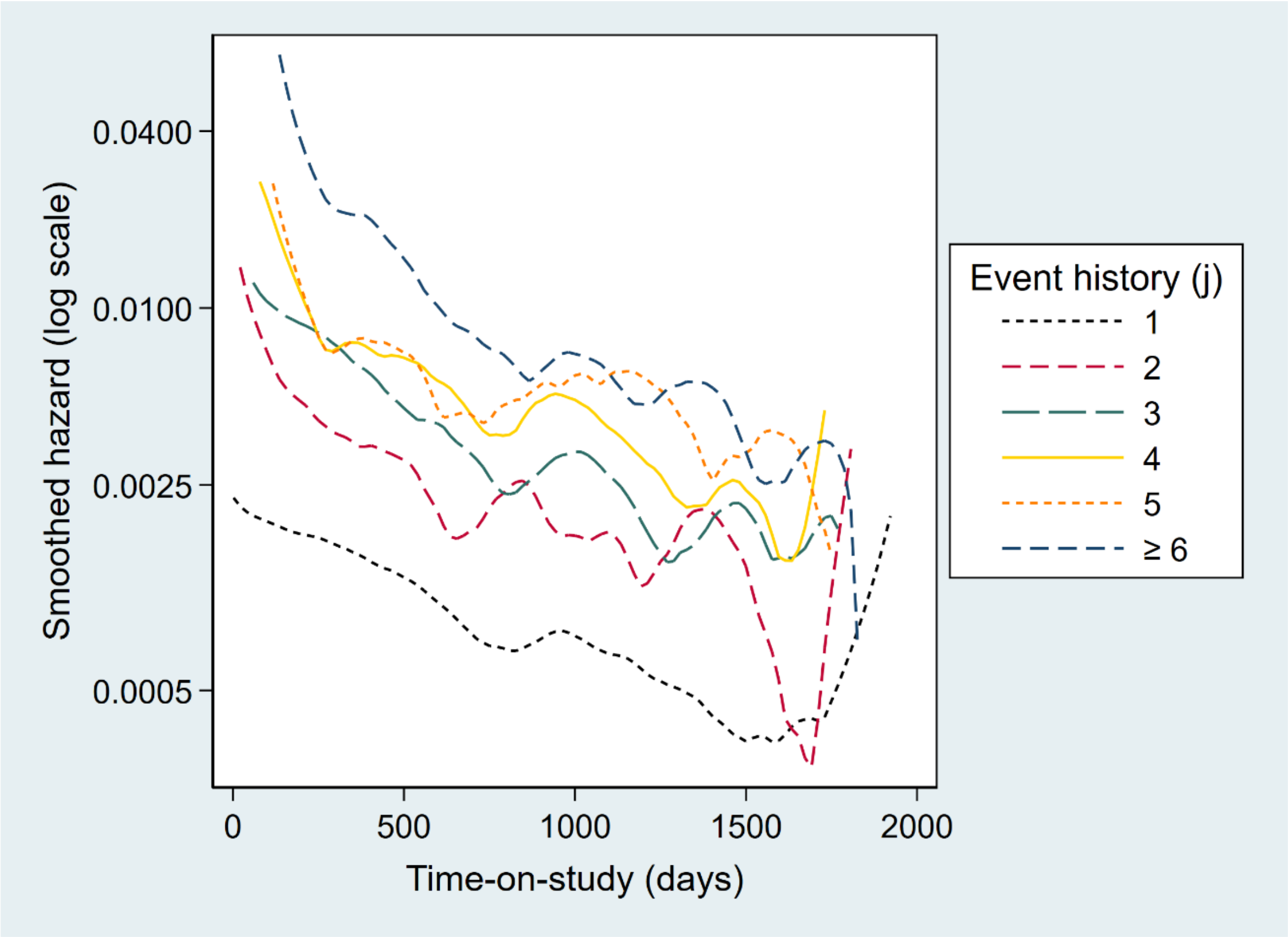

**Online Figure S1.** Hypothetical examples of the use of time-on-study (TOS) and gap time (GT) time-scales when hazard functions are increasing, decreasing or constant over time, in the presence of long-lasting event dependence. In column (a), the red line represents a $\ln[h(t)]$ function that is higher than the blue line by $\ln(2) = 0.69$. Times of the first events are generated according to the expectation based on the $\ln[h(t)]$ functions. Solid lines: hazards for time to first event; broken lines: hazards for time to second event after occurrence of the first event; solid dots: first events.

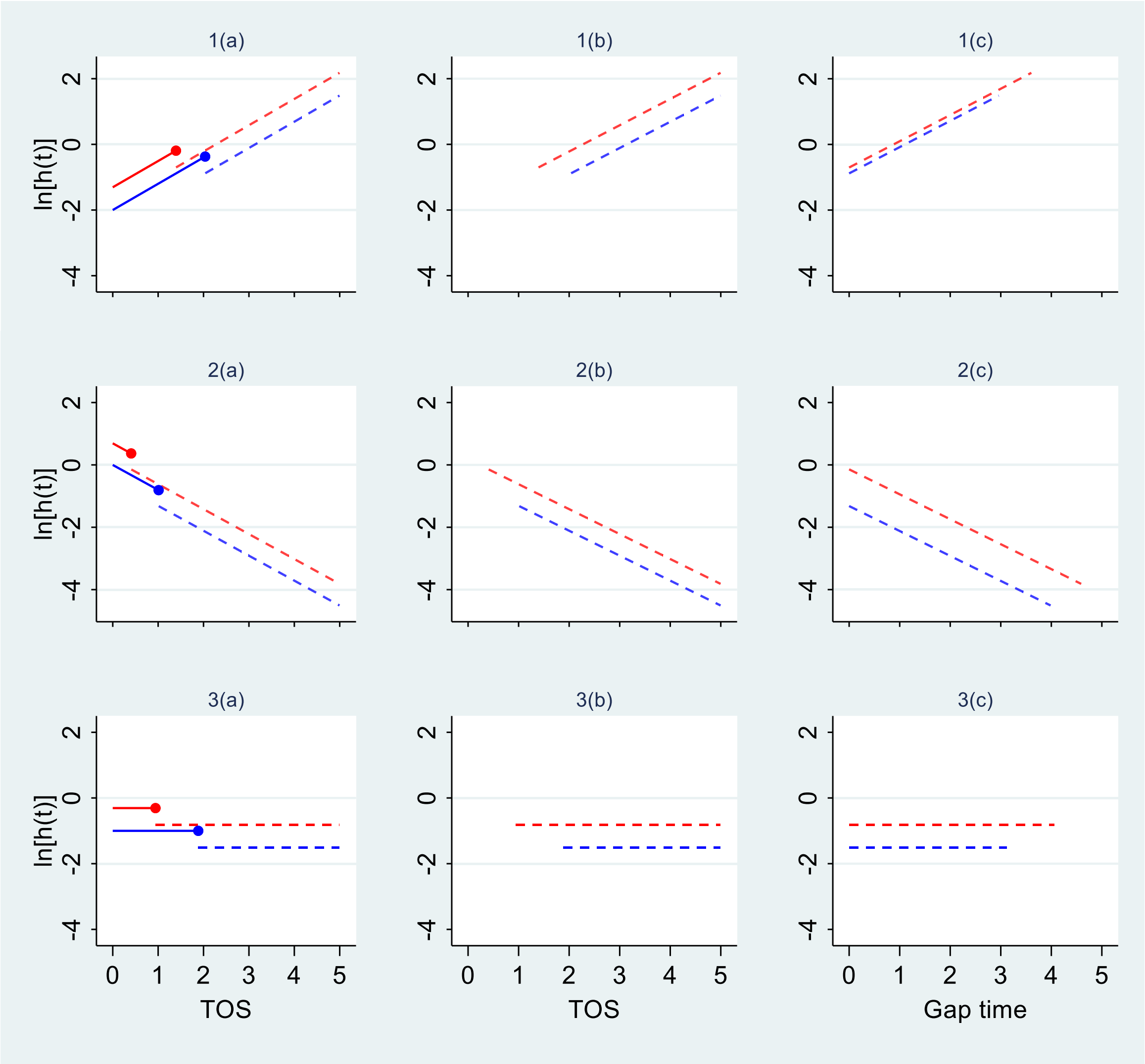

**Online Figure S2.** Hypothetical examples of the use of time-on-study (TOS) and gap time (GT) time-scales when hazard functions are increasing, decreasing or constant over time, in the presence of transient event dependence described in the simulation setting. In column (a), the red line represents a $\ln[h(t)]$ function that is higher than the blue line by $\ln(2) = 0.69$ but for event dependence. Times of the first events are generated according to the expectation based on the $\ln[h(t)]$ functions. Solid lines: hazards for time to first event; broken lines: hazards for time to second event after occurrence of the first event; solid dots: first events.

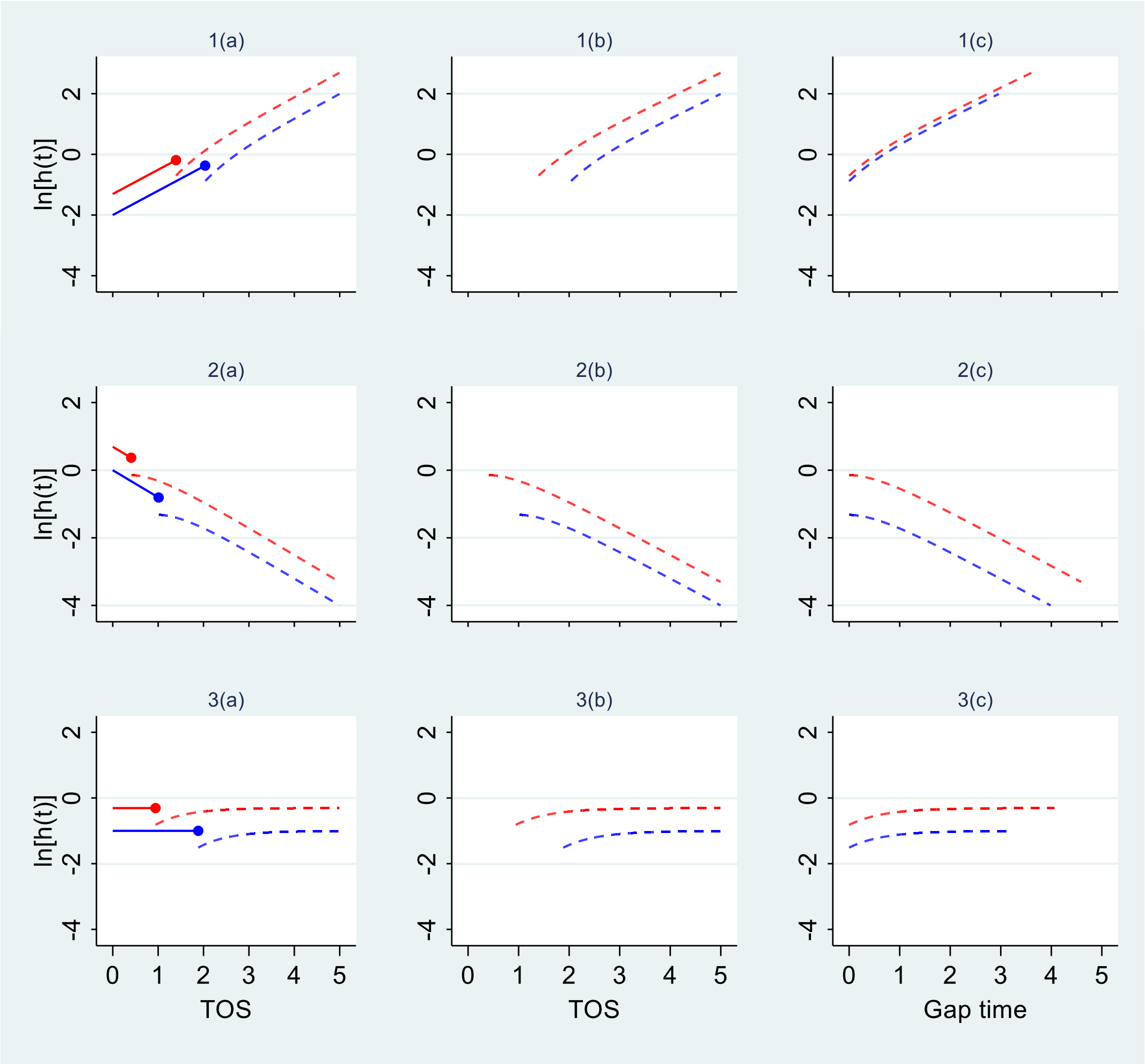

# **Online Supplementary Appendix A1.** Simulation methods and settings

## Generation of time-to-event data with long-lasting event dependency

Let $\tau_i$ be administrative censoring time of the $i$-th participant, $i = 1,2,\ldots,n$. Let $Z_i \sim Bernoulli(0.5)$ be time-constant exposure status for participant $i$. Recurrent event times $\{t_{ij}: i = 1,2,\ldots,n; j = 1,2,\ldots,n_i\}$ are generated from the hazard function of a Weibull distribution using the counting process time-scale:

$$\lambda_i(t) = kt^{k-1}\,\omega_i \exp\left(\beta_0 + \beta_1 Z_i + E_i(t)\right), \quad \text{for } k > 0, \qquad (1)$$

where $\omega_i$ is a Gamma distributed independent random variate with mean 1 and variance $\sigma^2$, $E_i(t)$ is the effect of event dependence. Let $E_i(t) = \zeta \ln(N_i(t) + 1)$, where $N_i(t)$ is the number of events the $i$-th participant has experienced before time $t$. $k = 1$ indicates the outcome event hazard is time constant; $k > 1$ indicates the outcome event hazard is increasing over time; $0 < k < 1$ indicates the outcome event hazard is declining over time. Data generation begins with generating observed follow-up time, $\tau_i \sim \text{Uniform}(a, b)$.

In these scenarios, the recurrent event times $\{t_{ij}: j = 1,2,\ldots,n_i\}$ are iteratively generated by following steps:

i. Set $t_{i0} = 0$, $N_i(t_{i1}) = 0$ and $j = 1$

ii. Generate a random number $U \sim \text{Unifrom}(0,1)$.

iii. Generate $t_{ij} = \left[t_{i,j-1}^{k} - \frac{\log(U)}{\exp(\beta_0 + \beta_1 Z_i + \zeta \ln(N_i(t)+1) + v_i)}\right]^{\frac{1}{k}}$; if $t_{ij} \geq \tau_i$, then let $t_{ij} = \tau_i$ be time at censoring. The iteration for participant $i$ stops here.

iv. If $t_{ij} < \tau_i$, then $t_{ij}$ is an event time, then update $j = j + 1$ and $N_i(t_{ij}) = N_i(t_{ij}) + 1$; repeat the process from step (ii) to generate next event time.

## Generation of time-to-event data with transient event dependency

$\tau_i$ and $Z_i$ are defined as above for each participant, $i = 1,2,\ldots,n$. Recurrent event times $\{t_{ij}: i = 1,2,\ldots,n; j = 1,2,\ldots,n_i\}$ are generated from the hazard function of a Weibull distribution using the counting process timescale with:

$$\lambda_i(t) = kt^{k-1}\,\omega_i \exp\left(\beta_0 + \beta_1 Z_i + E_i(t)\right), \quad \text{for } k > 0,$$

where the effect of event dependence $E_i(t) = \sum_{j=1}^{N_i(t)} \psi e^{-0.5(t - t_{ij})} I(t_{ij} < t)$.

In these scenarios, the recurrent event times $\{t_{ij}: j = 1,2,\ldots,n_i\}$ are iteratively generated by thinning method:

v. Set $t_{i0} = 0$; set the initial value of $t^*$ be 0.001 for participant $i$ and $j = 1$.

vi. Draw a random number $R \sim \text{Exp}(\bar{\lambda}_{ij})$, where $\bar{\lambda}_{ij}$ is a fixed value for participant $i$ while having $j-1$ events such that $\lambda_i(t) \leq \bar{\lambda}_{ij}, \text{ for } \forall t > t_{i,j-1}$. Here, $\bar{\lambda}_{ij} = k t_{sup,i}^{k-1} \omega_i \text{exp}\left(\beta_0 + \beta_1 Z_i + E_{sup,j-1}\right)$. If $k > 1$, then $t_{sup,i} = \tau_i$; otherwise, $t_{sup,i} = 0.001$. If $\psi > 0$, then $E_{sup,j-1} = (j-1)\psi$; otherwise, $E_{sup,j-1} = 0$.

vii. Update $t^* = t^* + R$. If $t^* \geq \tau_i$, then let $t_{ij} = \tau_i$ be time at censoring. The iteration for participant $i$ stops here.

viii. If $t^* < \tau_i$, generate a random number $U \sim \text{Unifrom}(0,1)$.

ix. If $U > \frac{\lambda_i(t^*)}{\bar{\lambda}_{ij}}$, repeat the process from step (ii). If $U \leq \frac{\lambda_i(t^*)}{\bar{\lambda}_{ij}}$, let $t^* = t_{ij}$ be an event time, then update $j = j + 1$; repeat the process from step (ii) to generate next event time.

## Set of simulation scenarios/parameters

We generate the observed follow-up time $\tau_i \sim \text{Uniform}(8, 10)$, and set true treatment effect $\beta_1 = \ln(2)$. We use different $\beta_0 s$ in relation to different patterns of event hazard in the scenarios of $\sigma^2 = 0.5 \text{ or } 1$, N=500 or 1000, with $\beta_0 = -1.0, -1.5, -2.0, -2.5 \text{ or } -3.0$ for $k = 0.5, 0.7, 1.0, 1.3 \text{ or } 1.5$, respectively, such that approximately 65% of participants have at least 1 event. While in the scenario of $\beta_1 = \ln(3), \sigma^2 = 0.5$, N= 1000, we specify $(\beta_0, k) = (-2.0, 0.7) \text{ or } (-3.0, 1.3)$, and in the scenario of transient event dependency with $\beta_1 = \ln(2), \sigma^2 = 0.5$, N= 1000, we specify $(\beta_0, k) = (-1.5, 0.7), (-2.5, 1.0) \text{ or } (-3.2, 1.3)$. Each scenario is evaluated with 500 replicates. We separately apply the conditional frailty model with stratifications for event history using TOS time-scale, GT time-scale, and the flexible model with GT time-scale. High-level strata were pooled into one stratum such that the pooled stratum includes at least 10 persons in each exposure group and the number of strata pooled is smallest to achieve the former requirement.

## Metrics

We present relative bias (%), root mean square error (RMSE) and coverage probability (CP). Relative bias (%) $= \frac{\widehat{\text{HR}} - \text{True HR}}{\text{True HR}} \times 100$, where $\widehat{\text{HR}} = \frac{1}{500} \sum_{i=1}^{500} \text{HR}_l$ is the mean of HR estimates in 500 replicates. RMSE = $\sqrt{\frac{1}{500} \sum_{l=1}^{500} (\text{HR}_l - \text{true HR})^2}$. CP (%) is coverage probability of 95% confidence interval in percentage.

**Online Table S1**. Relative bias (%) and root mean square error (RMSE) of the estimate of hazard ratio from CF-TOS, CF-GT and Flexi-CF-GT models, by pattens of baseline hazard ($k$) and levels of event dependency ($\zeta$); larger frailty variance than reference setting, $\sigma^2 = 1$.

| | | Relative bias (%) | | | RMSE | | |
| --- | --- | --- | --- | --- | --- | --- | --- |
| $k$ | $\zeta$ | CF-TOS | CF-GT | Flexi-CF-GT | CF-TOS | CF-GT | Flexi-CF-GT |
| 1.0 | 0 | -3.46 | 0.02 | -1.92 | 0.255 | 0.176 | 0.235 |
| 1.0 | -0.5 | -2.49 | 0.07 | -3.71 | 0.240 | 0.192 | 0.258 |
| 1.0 | 0.5 | 7.29 | 1.69 | 14.40 | 0.303 | 0.183 | 0.396 |
| 0.7 | 0 | -3.32 | 17.26 | 5.82 | 0.255 | 0.431 | 0.265 |
| 0.7 | -0.5 | -5.07 | 13.24 | 1.40 | 0.255 | 0.359 | 0.246 |
| 0.7 | 0.5 | 6.69 | 23.36 | 19.35 | 0.304 | 0.546 | 0.490 |
| 1.3 | 0 | -3.61 | -12.75 | -5.03 | 0.243 | 0.286 | 0.249 |
| 1.3 | -0.5 | -3.68 | -12.01 | -7.50 | 0.231 | 0.277 | 0.274 |
| 1.3 | 0.5 | 6.70 | -12.41 | 12.00 | 0.281 | 0.278 | 0.347 |

**Online Table S2**. Relative bias (%) and root mean square error (RMSE) of the estimate of hazard ratio from CF-TOS, CF-GT and Flexi-CF-GT models, by pattens of baseline hazard ($k$) and levels of event dependency ($\zeta$); smaller sample size than reference setting, N = 500.

| | | Relative bias (%) | | | RMSE | | |
|---|---|---|---|---|---|---|---|
| $k$ | $\zeta$ | CF-TOS | CF-GT | Flexi-CF-GT | CF-TOS | CF-GT | Flexi-CF-GT |
| 1.0 | 0 | -3.63 | -0.29 | -2.49 | 0.288 | 0.212 | 0.286 |
| 1.0 | -0.5 | -4.93 | -1.33 | -5.61 | 0.283 | 0.239 | 0.291 |
| 1.0 | 0.5 | 10.39 | 3.16 | 14.78 | 0.387 | 0.225 | 0.440 |
| 0.7 | 0 | -4.94 | 15.94 | 1.82 | 0.280 | 0.440 | 0.305 |
| 0.7 | -0.5 | -4.47 | 14.16 | 0.21 | 0.293 | 0.428 | 0.320 |
| 0.7 | 0.5 | 9.27 | 23.66 | 19.58 | 0.404 | 0.588 | 0.543 |
| 1.3 | 0 | -4.84 | -11.89 | -5.11 | 0.285 | 0.283 | 0.273 |
| 1.3 | -0.5 | -5.49 | -11.52 | -7.60 | 0.292 | 0.281 | 0.283 |
| 1.3 | 0.5 | 10.20 | -9.62 | 13.86 | 0.369 | 0.249 | 0.410 |

**Online Table S3**. Relative bias (%) and root mean square error (RMSE) of the estimate of hazard ratio from CF-TOS, CF-GT and Flexi-CF-GT models, by pattens of baseline hazard ($k$) and levels of transient event dependency ($\psi$); effect of event dependency decays over time.

| | | Relative bias (%) | | | RMSE | | |
| --- | --- | --- | --- | --- | --- | --- | --- |
| $k$ | $\psi$ | CF-TOS | CF-GT | Flexi-CF-GT | CF-TOS | CF-GT | Flexi-CF-GT |
| 1.0 | -0.5 | -4.81 | -8.81 | -5.05 | 0.239 | 0.231 | 0.252 |
| 1.0 | 0.5 | -11.36 | 17.66 | -12.05 | 0.415 | 0.437 | 0.364 |
| 0.7 | -0.5 | -10.96 | -1.39 | -6.40 | 0.253 | 0.173 | 0.234 |
| 0.7 | 0.5 | -0.71 | 63.64 | 12.00 | 0.162 | 1.344 | 0.340 |
| 1.3 | -0.5 | -4.16 | -10.51 | -4.16 | 0.252 | 0.249 | 0.258 |
| 1.3 | 0.5 | -4.32 | -9.78 | -14.15 | 0.357 | 0.320 | 0.485 |

**Online Table S4**. Relative bias (%) and root mean square error (RMSE) of the estimate of hazard ratio from CF-TOS, CF-GT and Flexi-CF-GT models, by pattens of baseline hazard ($k$) and levels of event dependency ($\zeta$); baseline hazard functions have steeper slopes than reference setting, $k$ = 0.5 or 1.5.

| | | Relative bias (%) | | | RMSE | | |
|---|---|---|---|---|---|---|---|
| $k$ | $\zeta$ | CF-TOS | CF-GT | Flexi-CF-GT | CF-TOS | CF-GT | Flexi-CF-GT |
| 0.5 | 0 | -3.01 | 36.58 | 17.23 | 0.231 | 0.787 | 0.421 |
| 0.5 | -0.5 | -3.44 | 28.63 | 10.98 | 0.217 | 0.634 | 0.323 |
| 0.5 | 0.5 | 6.56 | 47.98 | 29.05 | 0.274 | 1.012 | 0.644 |
| 1.5 | 0 | -4.10 | -15.92 | -4.50 | 0.233 | 0.334 | 0.224 |
| 1.5 | -0.5 | -3.81 | -14.44 | -5.48 | 0.214 | 0.305 | 0.227 |
| 1.5 | 0.5 | 6.55 | -14.96 | 9.90 | 0.266 | 0.316 | 0.300 |

**Online Table S5**. Relative bias (%) and root mean square error (RMSE) of the estimate of hazard ratio from CF-TOS, CF-GT and Flexi-CF-GT models, by pattens of baseline hazard ($k$) and levels of event dependency ($\zeta$); stronger exposure effect than reference setting, HR = 3.

| | | Relative bias (%) | | | RMSE | | |
| --- | --- | --- | --- | --- | --- | --- | --- |
| $k$ | $\zeta$ | CF-TOS | CF-GT | Flexi-CF-GT | CF-TOS | CF-GT | Flexi-CF-GT |
| 0.7 | 0 | -0.71 | 22.63 | 5.53 | 0.372 | 0.794 | 0.436 |
| 0.7 | -0.5 | -4.73 | 17.63 | -0.53 | 0.393 | 0.665 | 0.407 |
| 0.7 | 0.5 | 15.69 | 30.26 | 25.14 | 0.630 | 0.993 | 0.876 |
| 1.3 | 0 | -2.95 | -14.12 | -3.88 | 0.347 | 0.474 | 0.341 |
| 1.3 | -0.5 | -5.98 | -14.71 | -8.34 | 0.409 | 0.492 | 0.422 |
| 1.3 | 0.5 | 19.69 | -9.02 | 22.99 | 0.734 | 0.351 | 0.821 |

**Online Table S6**. Coverage probability for exposure effect estimate, by hazard ratio (HR), sample size (N), frailty variance ($\sigma^2$), pattern of event dependence ($\zeta$ = long-lasting, $\psi$ = transient), pattern of hazard function ($k$) and magnitude of event dependence.

| (HR, N, $\sigma^2$, $\zeta$ or $\psi$) | $k$ | $\zeta$ or $\psi$ | CF-TOS | CF-GT | Flexi-CF-GT |
| --- | --- | --- | --- | --- | --- |
| (2, 1000, 0.5, $\zeta$) | 1.0 | 0 | 68.4 | 93.2 | 73.8 |
| | 1.0 | -0.5 | 74.8 | 91.8 | 71.2 |
| | 1.0 | 0.5 | 74.4 | 91.0 | 67.0 |
| | 0.7 | 0 | 67.2 | 61.0 | 81.0 |
| | 0.7 | -0.5 | 73.2 | 67.4 | 78.4 |
| | 0.7 | 0.5 | 74.2 | 31.4 | 50.6 |
| | 1.3 | 0 | 71.0 | 36.6 | 68.8 |
| | 1.3 | -0.5 | 74.0 | 47.4 | 64.6 |
| | 1.3 | 0.5 | 73.4 | 40.0 | 67.0 |
| (2, 1000, 1, $\zeta$) | 1.0 | 0 | 75.2 | 93.6 | 80.8 |
| | 1.0 | -0.5 | 77.6 | 92.2 | 74.4 |
| | 1.0 | 0.5 | 74.2 | 91.4 | 64.6 |
| | 0.7 | 0 | 75.2 | 63.2 | 85.6 |
| | 0.7 | -0.5 | 73.4 | 78.8 | 85.2 |
| | 0.7 | 0.5 | 78.0 | 42.0 | 55.8 |
| | 1.3 | 0 | 77.8 | 45.8 | 74.8 |
| | 1.3 | -0.5 | 81.4 | 53.6 | 66.4 |
| | 1.3 | 0.5 | 75.4 | 44.6 | 69.6 |
| (2, 500, 0.5, $\zeta$) | 1.0 | 0 | 73.2 | 93.0 | 76.4 |
| | 1.0 | -0.5 | 76.6 | 88.2 | 74.4 |
| | 1.0 | 0.5 | 73.0 | 92.0 | 73.4 |
| | 0.7 | 0 | 74.4 | 77.4 | 83.2 |
| | 0.7 | -0.5 | 76.8 | 83.4 | 82.6 |
| | 0.7 | 0.5 | 75.2 | 58.6 | 69.0 |
| | 1.3 | 0 | 69.2 | 58.4 | 73.6 |
| | 1.3 | -0.5 | 70.4 | 64.0 | 68.8 |
| | 1.3 | 0.5 | 75.4 | 66.8 | 71.8 |
| (2, 1000, 0.5, $\psi$) | 1.0 | -0.5 | 76.2 | 72.6 | 74.0 |
| | 1.0 | 0.5 | 26.0 | 46.2 | 49.6 |
| | 0.7 | -0.5 | 50.8 | 91.8 | 65.6 |
| | 0.7 | 0.5 | 91.4 | 2.0 | 67.0 |
| | 1.3 | -0.5 | 74.8 | 65.4 | 74.0 |
| | 1.3 | 0.5 | 48.2 | 53.0 | 26.6 |
| (3, 1000, 0.5, $\zeta$) | 0.7 | 0 | 79.8 | 46.6 | 83.0 |
| | 0.7 | -0.5 | 73.6 | 64.4 | 79.8 |
| | 0.7 | 0.5 | 61.0 | 20.6 | 35.0 |
| | 1.3 | 0 | 79.6 | 39.2 | 79.4 |
| | 1.3 | -0.5 | 69.0 | 39.8 | 62.0 |
| | 1.3 | 0.5 | 45.0 | 63.8 | 38.2 |
| (2, 1000, 0.5, $\zeta$) | 0.5 | 0 | 69.6 | 14.0 | 56.2 |
| | 0.5 | -0.5 | 76.6 | 31.4 | 77.4 |
| | 0.5 | 0.5 | 73.2 | 2.8 | 21.6 |
| | 1.5 | 0 | 66.0 | 13.8 | 66.4 |
| | 1.5 | -0.5 | 73.0 | 23.2 | 65.8 |
| | 1.5 | 0.5 | 69.2 | 14.4 | 72.0 |